\documentclass[aps,pra,twocolumn,longbibliography,floatfix]{revtex4-2}
\usepackage{amsmath,amssymb}
\usepackage{graphicx}
\usepackage{booktabs}
\usepackage[colorlinks,allcolors=blue]{hyperref}
\newcommand{\um}{~$\mu$m}
\newcommand{\pum}{~$\mu$m$^{-1}$}

\newcommand{\TE}[1]{TE$_{#1}$}
\newcommand{\kref}{\kappa_{\rm ref}}
\newcommand{\qc}{q_c}

\begin{document}

\title{Counter-diabatic driving of a guided mode in the presence of a radiation continuum}

\author{Da-You Ni}
\author{Shuo-Yen Tseng}
\email{tsengsy@mail.ncku.edu.tw}
\affiliation{Department of Photonics, National Cheng Kung University, Tainan 701, Taiwan}

\date{\today}

\begin{abstract}
Counter-diabatic (CD) driving uses an auxiliary control to keep a system in its instantaneous eigenstate when its parameters are changed rapidly. For a bound state that is coupled to a continuum, the exact CD control would have to cancel the transitions to infinitely many states. Here we show that a single control can cancel nearly all of these transitions in a bent optical waveguide. The driving is a change of the waveguide width, which scatters a part of the guided mode into radiation. The control is a change of the curvature, which radiates light with the opposite phase. The cancellation is complete if the amplitudes radiated by the two changes have a constant real ratio for all directions and polarizations. We show that this is the case to a good approximation when the spatial frequency of the width change is below a threshold. The scattered light then has to tunnel through an evanescent region outside the bend, as in the case of bending loss, and this region determines the angular distribution regardless of which of the two changes has scattered the light. Three-dimensional calculations for silicon waveguides show that less than 0.6\% of the radiated power remains below the threshold, whereas up to 85\% remains above it. As a test, we apply the CD control to a microring with a varying width. The light follows the local mode with a deviation of less than 0.3\%, and the quality factor at a fixed optical path increases from $4\times10^3$ to $1.3\times10^5$ and is then limited by the bending loss.
\end{abstract}

\maketitle

\section{Introduction}
\label{sec:intro}
In adiabatic driving, the parameters of a system are changed slowly so that the system follows one of its eigenstates. When the change is fast, nonadiabatic transitions transfer a part of the population to other states. Shortcuts to adiabaticity (STA) have been developed to reach the result of the adiabatic evolution in a short time \cite{gueryodelin2019}. In counter-diabatic (CD) driving, an auxiliary interaction is added to cancel the nonadiabatic transitions, so that the system follows the eigenstates of a reference Hamiltonian at any speed \cite{demirplak2003,berry2009}. The auxiliary interaction has to cancel the coupling to every other state. For a system with two or three states, this is often possible with the controls that are available. For a system with many states, the exact auxiliary interaction contains more independent terms than there are controls, and approximate CD terms have to be constructed from the accessible controls \cite{sels2017}.

A bound state that is coupled to a continuum is an extreme case of this problem, because the number of partner states is infinite and the population transferred to them is lost. STA have been studied for open and dissipative systems \cite{vacanti2014,alipour2020,yin2022}, and they have been applied to the transfer of a localized state into a propagating mode of a continuum \cite{baksic2017}. Here we consider the opposite task, namely to drive a bound state rapidly without losing it to the continuum. At first sight, a continuum of couplings has to be canceled at the same time. A related question has been answered for static systems. A bound state in the continuum is formed when the waves radiated by different parts of a structure or by different resonances cancel each other \cite{friedrich1985,hsu2016}, and the number of parameters that have to be tuned depends on the number of radiation channels, that is, the directions and polarizations in which the light can leave \cite{yuan2020,abdrabou2023,bykov2024}. In this paper, we ask under which condition the transitions to a continuum can be canceled by a single control in a driven system.

\begin{figure*}[t]
\centering
\includegraphics[width=\textwidth]{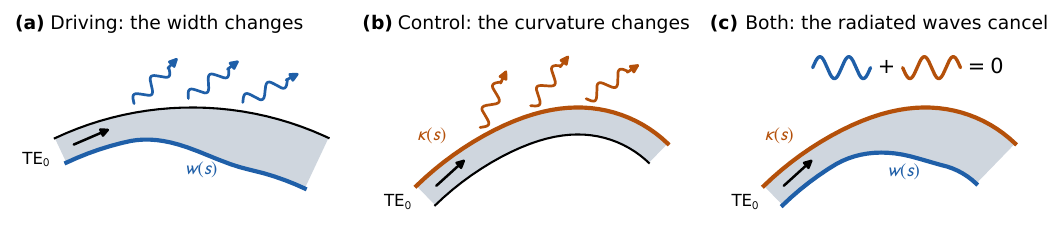}
\caption{Principle of the CD control in a waveguide bend seen from above. (a) A change of the width $w(s)$ is the driving and causes radiation. (b) A change of the curvature $\kappa(s)$ of the outer sidewall is the control. It also causes radiation. (c) When both changes are present, the two radiated waves have equal amplitudes and opposite phases and cancel each other. The phases are opposite because a widening of the waveguide moves the light inward, whereas an increase of the curvature moves it outward.}
\label{fig1}
\end{figure*}

Light in a dielectric waveguide is a suitable system to study this question. The propagation of a guided mode along the waveguide is analogous to the evolution of a bound state in time \cite{longhi2009,garanovich2012}, and the radiation modes form the continuum. The width and the curvature of the waveguide are two parameters that can be varied independently. CD driving has been applied to mode-evolution couplers \cite{tseng2013,tseng2014}, in which the auxiliary interaction can be realized by a bend of the coupler axis \cite{lee2026a}. The generator of the CD term is then the transverse momentum \cite{lee2026b}. In multimode bends, the auxiliary interaction is realized by a lateral displacement of the waveguide \cite{tseng2026bend}. In these devices, the couplings to be canceled are those between guided modes, and the coupling of the CD term to the radiation modes was neglected or treated as a separate loss. STA have also been extended to full-wave optics in junctions with a graded refractive index \cite{dellavalle2016}. In small bends and rings with a high index contrast, however, a change of the width couples the fundamental mode mainly to the radiation modes. This coupling limits adiabatic microrings \cite{watts2010}, in which the width is varied within a few micrometers. Low-loss bends and rings in which the width and the curvature are varied together have been designed with parametrized shapes, whose parameters were adjusted by simulations or measurements \cite{song2020,liu2021,deng2025}. General design criteria for adiabatic devices with several parameters have been given by Siriani and Tambasco \cite{siriani2021,tambasco2023}, and Karpov has recently analyzed the nonadiabatic loss of bends with the radiation included and identified the corresponding CD term, but its realization by the geometry of the waveguide was not given \cite{karpov2026}. It is not known how much of the radiation caused by a change of the width can be canceled by a change of the curvature.

In this paper, we consider a waveguide bend in which the width is changed along the propagation direction, as shown in Fig.~\ref{fig1}. The change of the width is the driving, and it scatters a part of the guided light into radiation. A change of the curvature also causes radiation, and we use it as the control to cancel the radiation caused by the driving. We show that the cancellation is nearly complete when the light radiated by the driving and the light radiated by the control have the same angular distribution in both amplitude and phase. This is the case when the width is changed slowly enough that the scattered light has to tunnel out of the bend. We explain the mechanism in Sec.~\ref{sec:theory} and verify it by three-dimensional (3-D) calculations in Sec.~\ref{sec:results}. In Sec.~\ref{sec:transport}, we relate the strength of the control to the transport of the light. In Sec.~\ref{sec:ring}, we test the CD control in a microring, in which the nonadiabatic loss accumulates in each round trip and can be measured by the quality factor ($Q$).

\section{Theory}
\label{sec:theory}
\subsection{Driving and control in a bent waveguide}
We consider a waveguide with a core of width $w(s)$ in a homogeneous cladding. The waveguide is described in the frame of its outer sidewall, where $s$ is the arc length, $y$ is the distance from the outer sidewall along the outward normal, $z$ is the direction perpendicular to the plane of the bend, and $\kappa(s)$ is the curvature of the outer sidewall. In this frame, a length $ds$ at the sidewall corresponds to a length $(1+\kappa y)ds$ at the distance $y$. With a time dependence of $\exp(-i\omega t)$, the transverse field components $\psi=(E_y,E_z,H_y,H_z)$ evolve along the waveguide according to
\begin{equation}
\frac{\partial\psi}{\partial s}=iN(w,\kappa)\,\psi,\qquad N(w,\kappa)=N_0(w)+\kappa N_1(w).
\label{eq:evo}
\end{equation}
This is the usual formulation of Maxwell's equations as an evolution along the waveguide \cite{johnson2002b}. The operator $N_0$ is that of a straight waveguide with the width $w$, and $\kappa N_1$ is the change of the operator due to the bend. The separation into two parts is exact, because the curvature enters Maxwell's equations only through the factor $1+\kappa y$. For example, one of the four equations is
\begin{equation}
\frac{\partial E_y}{\partial s}=i\omega\mu_0(1+\kappa y)H_z+\frac{\partial}{\partial y}\left[(1+\kappa y)E_s\right],
\label{eq:maxwell}
\end{equation}
where $E_s$ is given by the transverse components of the magnetic field and does not depend on $\kappa$. The terms without $\kappa$ belong to $N_0$, and the terms proportional to $\kappa$ belong to $\kappa N_1$. The bend increases the refractive index seen by the light toward the outer side \cite{heiblum1975}. Equation~(\ref{eq:evo}) has the form of the Schr\"odinger equation, in which $s$ plays the role of time and $N$ that of the Hamiltonian.

\begin{figure*}[t]
\centering
\includegraphics[width=\textwidth]{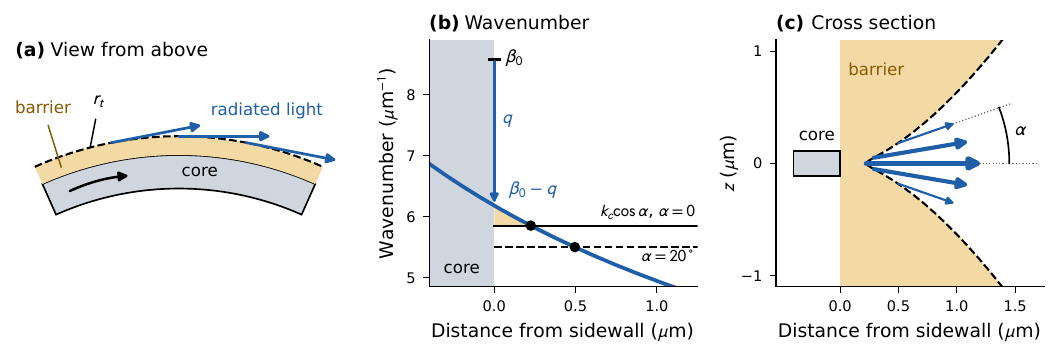}
\caption{Barrier at the outer side of a bend for $\bar w=0.40$\um, $\bar\kappa=0.25$\pum, and $q=2.4$\pum. (a) View from above. The scattered light is evanescent between the outer sidewall and the radius $r_t$ (shaded) and propagates freely outside it. (b) Wavenumber of the scattered light around the center of curvature against the distance from the outer sidewall (blue line). The barrier ends where this wavenumber is equal to $k_c\cos\alpha$ (dots). (c) Cross section of the waveguide. The dashed line shows the edge of the barrier in each direction $\alpha$ from the core. The thickness of the arrows indicates the calculated radiated power.}
\label{fig2}
\end{figure*}

At each $s$, the local modes satisfy $N\psi_m=\beta_m\psi_m$ and are orthogonal in the reciprocity product $(\cdot|\cdot)$ of waveguide theory \cite{snyder1983}. The fundamental quasi-transverse-electric (\TE0) mode is labeled by $m=0$. Expanding the field in the local modes with amplitudes $a_m(s)$, we obtain
\begin{equation}
\frac{da_m}{ds}=i\beta_ma_m-\sum_{n\ne m}\frac{g^w_{mn}w'+g^\kappa_{mn}\kappa'}{\beta_n-\beta_m}\,a_n ,
\label{eq:cmt}
\end{equation}
where $g^w_{mn}=(\psi_m|\partial_wN|\psi_n)$, $g^\kappa_{mn}=(\psi_m|N_1|\psi_n)$, and the prime denotes the derivative with respect to $s$. The term with $w'$ is the nonadiabatic coupling caused by the driving, and the term with $\kappa'$ is the coupling caused by the control. For a single partner mode $m=1$, the two terms cancel at every position when
\begin{equation}
\frac{d\kappa}{ds}=-\frac{g^w_{10}}{g^\kappa_{10}}\,\frac{dw}{ds}.
\label{eq:cd}
\end{equation}
The change of the curvature then acts as the CD term. In a small bend, however, the \TE0 mode is coupled to infinitely many radiation modes, and the ratio in Eq.~(\ref{eq:cd}) could be different for each of them. The curvature is thus a CD control in a restricted sense, similar to the approximate CD driving of many-body systems, in which the auxiliary term is chosen from the accessible controls by a variational principle \cite{sels2017}. We therefore ask how much of the light radiated by the driving can be canceled by the control. Whether the light also follows the local mode within the passage is examined in Sec.~\ref{sec:ring}.

\subsection{Condition for the cancellation}
\label{sec:patterns}
An arbitrary change of the width can be decomposed into its spatial frequencies. We therefore consider a bend of constant width $\bar w$ and curvature $\bar\kappa$, in which both parameters are modulated weakly at a spatial frequency $q$,
\begin{equation}
w=\bar w+u_w\cos qs,\qquad \kappa=\bar\kappa+u_\kappa\cos qs .
\label{eq:mod}
\end{equation}
The amplitude $u_w$ is given by the driving, and the amplitude $u_\kappa$ of the control can be chosen. A fast change of the width contains high spatial frequencies, so that $q$ is a measure of the speed of the driving. The modulation acts like a grating and scatters light from the \TE0 mode with the propagation constant $\beta_0$ to a field that varies as $\exp[i(\beta_0-q)s]$. A part of the scattered light is radiated into the cladding. The light that is scattered to $\beta_0+q$ is hardly radiated and can be neglected.

The radiated light leaves the bend in different directions. For a given $q$, a direction is specified by the angle $\alpha$ from the plane of the bend, as shown in Fig.~\ref{fig2}(c). Each angle and polarization is one radiation channel. We denote by $A_w(\alpha)$ the amplitude of the light that is radiated at the angle $\alpha$ when only the width is changed by a unit amount, and by $A_\kappa(\alpha)$ the corresponding amplitude when only the curvature is changed. The functions $A_w(\alpha)$ and $A_\kappa(\alpha)$ are the radiation patterns of the driving and of the control. When both changes are present, the amplitudes add at each angle, and the power radiated per unit length is
\begin{equation}
P=\int\left|u_wA_w(\alpha)+u_\kappa A_\kappa(\alpha)\right|^2d\alpha ,
\label{eq:P}
\end{equation}
where the integral includes the sum over the two polarizations.

Equation~(\ref{eq:P}) shows what is required for the cancellation. The light at the angle $\alpha$ vanishes by destructive interference when the two radiated waves have equal amplitudes and opposite phases, that is, when $u_\kappa=-r(\alpha)u_w$ with the ratio
\begin{equation}
r(\alpha)=\frac{A_w(\alpha)}{A_\kappa(\alpha)} .
\label{eq:r}
\end{equation}
The control has only one real amplitude $u_\kappa$, which has to satisfy this condition for all the radiated light at the same time. The cancellation is therefore complete only if $r(\alpha)$ is the same real constant for all angles and both polarizations, that is, if the two radiation patterns have the same shape in amplitude and phase. An identical angular distribution of the power is not sufficient, because the phase difference between the two waves could still vary. When the condition is satisfied, a single control is sufficient, although the number of radiation modes is infinite. Otherwise, a part of the light remains, and we choose the amplitude of the control such that $P$ is minimized, which gives
\begin{equation}
u_\kappa=\chi(q)\,u_w,\qquad \chi(q)=-\frac{\mathrm{Re}\int A_\kappa^*A_w\,d\alpha}{\int|A_\kappa|^2\,d\alpha} ,
\label{eq:chi}
\end{equation}
and the fraction of the radiated power that remains is
\begin{equation}
\eta(q)=1-\frac{\left(\mathrm{Re}\int A_\kappa^*A_w\,d\alpha\right)^2}{\int|A_w|^2\,d\alpha\int|A_\kappa|^2\,d\alpha} .
\label{eq:eta}
\end{equation}
The remaining loss $\eta$ is zero when $r$ is a real constant and increases when $r$ varies with the angle or the polarization. Since $\chi$ can be chosen at each $q$ separately, the control for an arbitrary small change $w(s)$ is obtained by multiplying each of its Fourier components by $\chi(q)$.

\subsection{Barrier at the outer side of the bend}
\label{sec:channels}
\begin{figure*}[t]
\centering
\includegraphics[width=\textwidth]{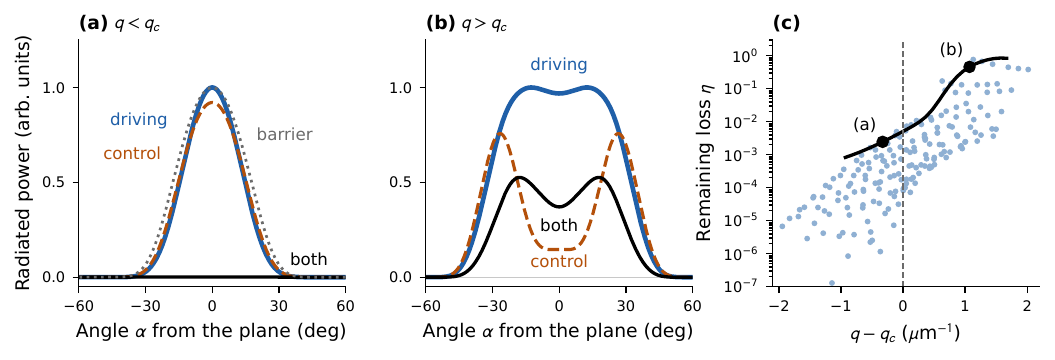}
\caption{(a), (b) Power radiated by the driving alone (solid blue line), by the control alone (dashed line), and by both (black line) against the angle from the plane of the bend for $\bar w=0.40$\um\ and $\bar\kappa=0.25$\pum. The spatial frequency is (a) $q=2.4$\pum\ and (b) $q=3.8$\pum, and the threshold is $\qc=2.73$\pum. The dotted line is the calculated transmission of the barrier normalized to its value in the plane. (c) Fraction $\eta$ of the power that remains with the control against $q-\qc$. The points are 180 combinations of the width, the curvature, and the spatial frequency. The line is the waveguide in (a) and (b).}
\label{fig3}
\end{figure*}

We now explain why the ratio $r$ is nearly constant when the width is not changed too fast. The explanation is based on the well-known picture of the bending loss \cite{heiblum1975,marcuse1976}. The scattered light travels around the center of curvature with a wavenumber of $\beta_0-q$ at the outer sidewall, which is at the radius $R=1/\bar\kappa$. Since the phase fronts rotate around the center, the wavenumber at a larger radius $r$ is smaller and equal to $(\beta_0-q)R/r$, as shown in Fig.~\ref{fig2}(b). Light that is radiated into the cladding at the angle $\alpha$ has a wavenumber of $k_c\cos\alpha$ in the plane of the bend, where $k_c$ is the wavenumber in the cladding. The scattered light can therefore propagate freely only outside the radius
\begin{equation}
r_t(\alpha)=\frac{\beta_0-q}{k_c\cos\alpha}\,R .
\label{eq:rt}
\end{equation}
Between the outer sidewall and $r_t$, the light is evanescent and has to tunnel through this region, which we call the barrier. In the case of $q=0$, this is the process that causes the bending loss of the guided mode. The bending loss is present in a uniform bend and remains even when the mode is followed perfectly, whereas the nonadiabatic loss is caused by the changes of the width and the curvature and vanishes when they are slow.

The width of the barrier depends on the direction. As shown in Fig.~\ref{fig2}(c), the barrier is narrowest in the plane of the bend and becomes wider when the angle $\alpha$ increases. For the waveguide in Fig.~\ref{fig2}, it is 0.23\um\ wide at $\alpha=0$ and 0.50\um\ wide at $\alpha=20^\circ$. Since the transmission decreases exponentially with the width of the barrier, only light close to the plane of the bend is radiated. The same selection of the direction is known from the tunnel ionization of atoms \cite{delone1991}.

The amplitudes radiated by the driving and by the control can be written as
\begin{equation}
A_w(\alpha)=T(\alpha)S_w(\alpha),\qquad A_\kappa(\alpha)=T(\alpha)S_\kappa(\alpha),
\label{eq:TS}
\end{equation}
where $T$ describes the transmission of the barrier and $S_w$ and $S_\kappa$ describe the excitation of the light in the core by the two changes. The transmission is the same in both cases, because the barrier does not depend on how the light has been scattered. It therefore cancels in the ratio $r=S_w/S_\kappa$ in Eq.~(\ref{eq:r}). The strong dependence of the radiation on the angle is contained in $T$, whereas $S_w$ and $S_\kappa$ vary only slowly within the narrow range of angles that is transmitted. The ratio $r$ is thus nearly constant. It is also nearly real, because the core is almost a closed system without loss when the transmission of the barrier is weak, and the two changes then excite light with either the same phase or opposite phases. These arguments apply to each polarization separately. The ratio can be different for the two polarizations, but more than 90\% of the light that passes through the barrier has the polarization of the \TE0 mode in the waveguides considered here.

The barrier exists at all angles as long as $\beta_0-q>k_c$. A single control is therefore expected to be sufficient when the spatial frequency of the driving is below the threshold
\begin{equation}
\qc=\beta_0-k_c .
\label{eq:qc}
\end{equation}
Above the threshold, there is no barrier for angles with $\cos\alpha>(\beta_0-q)/k_c$. The light is then radiated freely into a wide range of angles, in which $S_w$ and $S_\kappa$ depend on the angle in different ways, and the cancellation is expected to be incomplete.

\section{Cancellation of the radiation}
\label{sec:results}
We verify this explanation by 3-D calculations of a 220-nm-thick silicon core ($n=3.476$) in silica ($n=1.444$) at a wavelength of 1.55\um, for which $k_c=5.85$\pum. The light scattered by a small change of the width or of the curvature is calculated with a finite-element mode solver and resolved into the angles $\alpha$ outside the core. The details are given in the Appendix.

In Figs.~\ref{fig3}(a) and (b), we show the radiation patterns for a waveguide with a width of 0.40\um\ and a curvature of 0.25\pum, for which the threshold is $\qc=2.73$\pum. The pattern of the control is shown for the amplitude in Eq.~(\ref{eq:chi}). At $q=2.4$\pum, which is below the threshold, the radiation patterns of the driving and of the control have nearly the same shape, which is close to the calculated transmission of the barrier (dotted line). For the polarization of the \TE0 mode, which carries 98\% of the power, the ratio $r$ varies by 8\% in magnitude and by less than 0.1$^\circ$ in phase within the angles that contain 90\% of the power. For the other polarization, the mean value of $r$ differs by 17\% in magnitude and 1.4$^\circ$ in phase. The condition for the cancellation is thus satisfied to a good approximation, and only 0.25\% of the power remains when both changes are present. At $q=3.8$\pum, which is above the threshold, there is no barrier for angles up to 35$^\circ$, and the light is radiated into a wider range of angles. The two patterns now have different shapes, and the phase of $r$ varies by about 70$^\circ$ for the polarization of the \TE0 mode. As a result, 46\% of the power remains.

In Fig.~\ref{fig3}(c), we show the remaining loss for widths between 0.40 and 0.65\um, curvatures between 0.17 and 0.70\pum, and spatial frequencies between 2.2 and 4.0\pum. The line shows a finer scan of the spatial frequency for the waveguide in Figs.~\ref{fig3}(a) and (b), which is one of the least favorable cases. In all the cases below the threshold, the remaining loss is smaller than 0.6\%, and its median is 0.01\%. Above the threshold, it increases rapidly and reaches 85\%. The transition is gradual, and the remaining loss is still below 0.5\% for widths of at least 0.45\um\ when the threshold is exceeded by up to 0.5\pum. The results confirm that a single control is sufficient when the light has to tunnel out of the bend.

\section{Strength of the control and transport of the light}
\label{sec:transport}
We now relate the ratio $\chi$ of the curvature change to the width change to the transport of the light. When a waveguide is displaced sideways by $D(s)$ from a path with the curvature $\bar\kappa$, the curvature of its outer sidewall becomes, to first order in $D$,
\begin{equation}
\kappa=\bar\kappa-\frac{d^2D}{ds^2}-\bar\kappa^2D .
\label{eq:geo}
\end{equation}
A displacement $D=u_D\cos qs$ is thus equivalent to a curvature change with the amplitude $(q^2-\bar\kappa^2)u_D$.

When the waveguide is widened with its outer sidewall fixed, the light moves inward. The position of the light relative to the outer sidewall is given by
\begin{equation}
y_0(w,\kappa)=\frac{1}{\beta_0}\frac{\partial\beta_0}{\partial\kappa} ,
\label{eq:y0}
\end{equation}
because the propagation constant of light at the distance $y$ from the outer sidewall is changed by the factor $1+\kappa y$. For $\bar\kappa=0.50$\pum, the light is 203~nm inside the outer sidewall at a width of 0.40\um\ and 308~nm at 0.60\um. To keep the light on its path, the waveguide has to be displaced outward by $|\partial y_0/\partial w|$ for a unit change of the width. The required ratio of the curvature change to the width change is therefore
\begin{equation}
\chi_{\rm tr}(q)=\left(q^2-\bar\kappa^2\right)\left|\frac{\partial y_0}{\partial w}\right| .
\label{eq:chitr}
\end{equation}
Equation~(\ref{eq:chitr}) describes a waveguide that is moved around the light while the light itself stays at rest. This is the same principle as in the fast transport of trapped particles, in which the inertial force is compensated by an additional force \cite{torrontegui2011,an2016}. Ladouceur and Labeye have used a similar idea for weakly guiding bends \cite{ladouceur1995}.

\begin{figure}[t]
\centering
\includegraphics[width=\columnwidth]{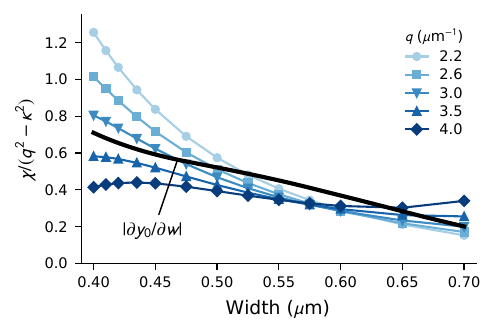}
\caption{Ratio $\chi$ of the curvature change to the width change divided by $q^2-\bar\kappa^2$ against the width for $\bar\kappa=0.50$\pum\ and five spatial frequencies. The thick line is the shift of the light per unit change of the width in Eq.~(\ref{eq:chitr}).}
\label{fig4}
\end{figure}

In Fig.~\ref{fig4}, we compare the calculated ratio with Eq.~(\ref{eq:chitr}). They agree to within 25\% for widths between 0.475 and 0.60\um\ at all the spatial frequencies. The deviations are larger in narrower waveguides, in which the light is weakly confined and does not move as a rigid body. The transport of the light thus explains the sign and the magnitude of the control. The remaining difference could be attributed to the change of the size of the light when the waveguide is widened. The light scattered by this change is radiated through the same barrier and has the same radiation pattern. It is therefore canceled as well when $\chi$ is used instead of $\chi_{\rm tr}$.

\section{Test in a microring}
\label{sec:ring}
\subsection{Local form of the control}
For a passage in which the width changes by a finite amount, the control has to be expressed in a local form. We approximate the dependence of the ratio on the spatial frequency by
\begin{equation}
\chi(q)\approx\chi_0+\rho q^2 ,
\label{eq:chiq}
\end{equation}
where $\chi_0$ and $\rho$ depend on the local width and curvature and are obtained by minimizing the loss at the five spatial frequencies (see the Appendix). The loss that remains with one pair of coefficients is below 1\% for widths between 0.475 and 0.65\um. According to Eq.~(\ref{eq:geo}), the term $\rho q^2$ is realized by an outward displacement of the outer sidewall in proportion to the width. The control then consists of two parts,
\begin{equation}
\frac{dD}{ds}=\rho\,\frac{dw}{ds},\qquad
\frac{d\kref}{ds}=\left(\chi_0+\rho\,\kref^2\right)\frac{dw}{ds} ,
\label{eq:rule}
\end{equation}
where $\kref$ is the curvature of a reference path and $D$ is the displacement of the outer sidewall from it.

\begin{figure}[t]
\centering
\includegraphics[width=\columnwidth]{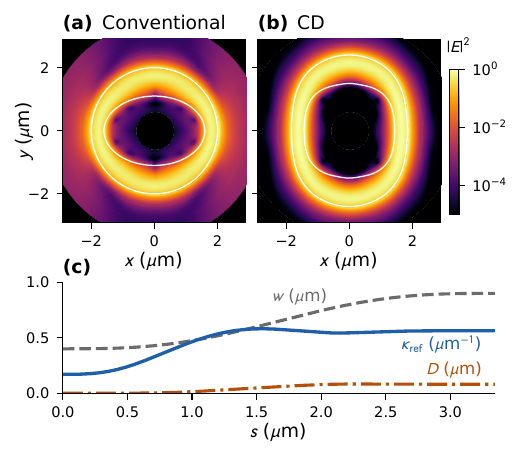}
\caption{(a), (b) Intensity in the middle plane of the silicon layer of the conventional ring with an outer radius of 2\um\ and of the CD ring, both with $W_2=0.90$\um, for one resonance near 1.55\um, normalized to the maximum. The narrow sections are at the left and the right. (c) Width $w$, curvature $\kref$ of the reference path, and displacement $D$ along one quarter of the CD ring.}
\label{fig5}
\end{figure}

We test the control in a microring whose width changes from 0.40\um\ to a largest width $W_2$ and back twice in each round trip. Such rings are used to combine a narrow coupling section with a wide section for a contact \cite{watts2010}. In the conventional design, the outer sidewall is a circle and the inner sidewall is an ellipse, so that the width is the only parameter that changes. In the CD ring, the width of each quarter changes as
\begin{equation}
w(u)=w_{\min}+\left(W_2-w_{\min}\right)\left[u-\frac{\sin(2\pi u)}{2\pi}\right],
\label{eq:width}
\end{equation}
where $u=s/S$ and $S$ is the length of the quarter. The curvature follows from Eq.~(\ref{eq:rule}). The curvature at the narrow section and the length $S$ are determined by the closure of the ring and by the optical path, which is set to 47.5\um\ and corresponds to a free spectral range of 50~nm. No parameter of the shape is optimized. The control for $W_2=0.90$\um\ is shown in Fig.~\ref{fig5}(c). The quarter has a length of $S=3.34$\um, and the width changes mainly at a spatial frequency of 0.94\pum. This is far below the threshold, which is between 2.85 and 3.05\pum\ in the narrow part of the ring, where the coupling to the radiation is strong. The third harmonic at 2.82\pum\ has an amplitude of only 18~nm and is still below the threshold.

\subsection{Results}
We calculate the resonances with a 3-D finite-element mode solver and verify the results by 3-D finite-difference time-domain (FDTD) simulations \cite{oskooi2010}. The rings are simulated without a bus waveguide, so that the $Q$ is limited by radiation. To separate the nonadiabatic loss from the bending loss, we also integrate the loss of uniform rings with the local width and curvature along the ring, which gives the $Q$ that would be obtained if the light followed the \TE0 mode perfectly.

\begin{figure}[t]
\centering
\includegraphics[width=\columnwidth]{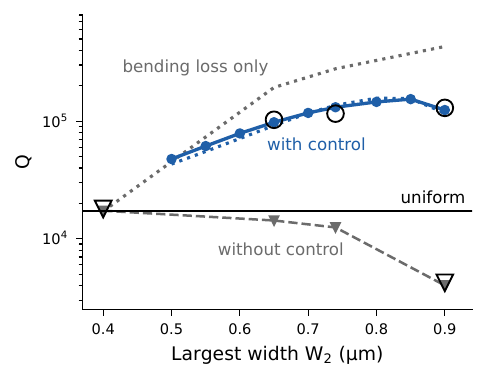}
\caption{Quality factor at 1.55\um\ of rings with an optical path of 47.5\um\ against the largest width $W_2$. Lines and filled symbols are calculated with the mode solver, and open symbols are FDTD results. The dotted lines show the $Q$ that the bending loss alone would give. The horizontal line is the uniform 0.40-$\mu$m-wide ring.}
\label{fig6}
\end{figure}

In Fig.~\ref{fig6}, we show the $Q$ obtained with the mode solver against the largest width. Without the control, the $Q$ decreases from 17\,300 for the uniform 0.40-$\mu$m-wide ring to 4010 for $W_2=0.90$\um. With the CD control, the $Q$ is 124\,400, which is 31 times higher. The FDTD simulations confirm these values to within 6\%, with a $Q$ of 4220 without the control and 129\,800 with it. For all the CD rings with $W_2$ between 0.50 and 0.90\um, the $Q$ agrees with the value expected from the bending loss alone to within 11\%, so that the nonadiabatic loss is removed within the accuracy of the calculation. The improvement is not due to a gentler bend, because the bending loss of the CD ring is higher than that of the conventional ring.

In Figs.~\ref{fig5}(a) and (b), we show the intensity in the ring. Without the control, light is radiated near the narrow sections. With the control, the distance between the light and the reference path varies by only 28~nm, although the inner sidewall moves by 419~nm. The waveguide is thus moved around the light as in the transport picture.

\begin{figure}[t]
\centering
\includegraphics[width=\columnwidth]{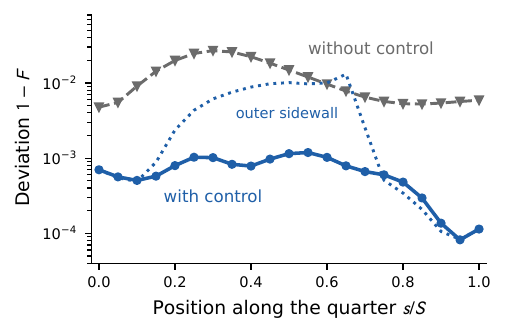}
\caption{Deviation $1-F$ of the field in the ring from the local \TE0 mode along one quarter of the rings with $W_2=0.90$\um\ and an optical path of 47.5\um. The local mode is that of a uniform bend with the local width and the curvature of the reference path, and the cross sections are normal to this path. The dotted line is obtained for the ring with the control with the cross sections normal to the outer sidewall and with its local curvature. The narrow section is at $s=0$.}
\label{fig:follow}
\end{figure}

A high $Q$ shows that little light is lost, but it does not show that the \TE0 mode is followed within the passage. In Fig.~\ref{fig:follow}, we therefore show the deviation $1-F$, where $F$ is the normalized overlap in Eq.~(\ref{eq:F}) of the field in the ring with the \TE0 mode of a uniform bend that has the local width and the local curvature $\kref$. Without the control, the deviation is between 0.5\% and 2.7\%. With the control, it is at most 0.12\% along the entire passage and 0.01\% in the wide section. It remains below 0.3\% when all components of the electric field are included (see the Appendix). The light thus follows the local mode of the reference path closely, although only the radiated power was minimized in the design. In the frame of the outer sidewall, the deviation reaches 1.3\%, because the light moves sideways relative to the sidewall and has a transverse momentum. This momentum is supplied by the displacement $D$, which is the CD term in the frame of the reference path \cite{lee2026b}. The control also makes the passage shorter. A larger ring without the control needs a passage of 5.8\um\ instead of 3.34\um\ to reach the same loss per round trip.

\section{Limits of a single control}
\label{sec:limits}
The results show two limits of CD driving with one control. The first limit is the speed. When a considerable part of the spectrum of $w(s)$ is above the threshold $\qc$, the ratio $r$ varies with the angle, and a part of the light remains. The threshold corresponds to a length of $2\pi/\qc\approx2$\um\ for the silicon waveguides considered here. The second limit is the bending loss of the \TE0 mode itself, which is not a nonadiabatic effect and determines the $Q$ of the rings with the control. It cannot be canceled by the control, but it can be reduced by the choice of the width profile, the largest width, and the size of the ring. In this choice, the nonadiabatic loss also has to be considered, because the width still has to change slowly near the narrow section, where the coupling to the radiation is strong. In larger rings with $W_2=0.90$\um, the coupling to the \TE1 mode of the wide section also has to be included in the calculation of $\chi$.

\section{Conclusion}
\label{sec:concl}
We have shown that the nonadiabatic transitions from a guided mode to a continuum of radiation modes can be canceled almost completely by a single CD control. The light radiated by a change of the width is canceled completely by a change of the curvature when the ratio of the two radiated amplitudes is a real constant for all angles and both polarizations. This is the case to a good approximation when the spatial frequency of the driving is below a threshold, because the scattered light then has to tunnel through a barrier at the outer side of the bend, which determines the shape of both radiation patterns. Three-dimensional calculations for silicon waveguides show that less than 0.6\% of the radiated power remains below the threshold. In a microring with a varying width, the light follows the local mode with a deviation of less than 0.3\%, and the $Q$ increases from $4\times10^3$ to $1.3\times10^5$ at the same optical path. The argument for the cancellation uses only the tunneling and the low loss of the bound state, and it should therefore also apply to other bound states that are driven rapidly. When the driving does not excite a particle above the top of a potential barrier, the particle can escape only by tunneling, and the barrier transmits mainly particles with a small momentum parallel to its surface, as in the tunnel ionization of atoms \cite{delone1991}. The ratio of the waves emitted by the driving and by the control is then expected to be nearly constant and real, so that a single control could cancel most of the loss, for example the acceleration of an optical potential \cite{bharucha1997}, which corresponds to the curvature of the waveguide.

\begin{acknowledgments}
This work was supported by the National Science and Technology Council, Taiwan (Grants No. 114-2221-E-006-049-MY3, No. 115-2640-E-005-001, and No. 115-2640-E-005-002).
\end{acknowledgments}

\section*{Data availability}
The data and the program code that support the findings of this article are available from the author upon reasonable request.

\appendix*
\section{Numerical methods}
\label{app:num}
The mode solver calculates the fields of a ring with the sidewalls $r_i(\theta)$ and $r_o(\theta)$ in cylindrical coordinates. A coordinate transformation $r(\varrho,\theta)$ maps both sidewalls onto constant values of $\varrho$, so that the permittivity does not depend on $\theta$ and the shape of the ring enters only through the metric tensor of the transformation. A moving sidewall would otherwise require special care in perturbation theory, because the normal component of the electric field is discontinuous there \cite{johnson2002}. The fields are expanded in angular orders and in curl-conforming finite elements in the $(\varrho,z)$ plane, which are cubic in $\varrho$ and quadratic in $z$. Perfectly matched layers terminate the domain. For the response of the \TE0 mode, two angular orders $m_0$ and $m_0-qR$ are used, and the derivatives with respect to the width and the curvature are calculated by central differences with displacements of 1~nm. The derivative $\partial y_0/\partial w$ is obtained from the propagation constants on a grid of 19 widths and seven curvatures, to which a smoothing spline is fitted.

To resolve the scattered light into angles, the components $H_z$ and $E_z$ of its field at a distance of 0.2\um\ from the outer sidewall are transformed from $z$ to the wavenumber $k_c\sin\alpha$ and divided by the Hankel function $H^{(1)}_{m'}(k_cr\cos\alpha)$ of the order $m'=(\beta_0-q)R$, which describes an outgoing cylindrical wave. The two components give the two polarizations, and the polarization of the \TE0 mode corresponds to $H_z$. The resulting amplitudes are weighted so that the integral of their squares is proportional to the power carried to infinity. The transmission of the barrier in Fig.~\ref{fig3}(a) is $|H^{(1)}_{m'}(k_cR\cos\alpha)|^{-2}$. The integral of $A_\kappa^*A_w$ is real in a lossless and reciprocal structure. We have confirmed that a complex $\chi$ reduces the remaining loss by less than 0.003\% of the initial loss. A smooth window is applied at heights between 2.6 and 3.8\um\ above the center of the silicon layer. The line in Fig.~\ref{fig3}(c) contains 27 spatial frequencies between 1.8 and 4.4\pum. For three waveguides at all five spatial frequencies, the remaining loss changes by less than 6\% of its value when quartic elements or vertical elements of half the size are used, or when the absorbing layer is moved outward by 0.4\um.

For the design of the rings, the loss is calculated from the imaginary part of the change of $\beta_0$ in second-order perturbation theory, which includes all the guided, leaky, and radiation modes. For the cases in Fig.~\ref{fig3}(c), the values of $\chi$ obtained in this way agree with Eq.~(\ref{eq:chi}) to within 0.04\% in the median and 5.4\% at most. The remaining loss differs by less than 0.2\% of the initial loss at curvatures up to 0.35\pum, except for a few cases in which the loss is too weak to be calculated accurately. Below the threshold, it is higher by up to 0.8\% of the initial loss at 0.50\pum\ and 2.7\% at 0.70\pum. We attribute this difference to the interference with the bending loss of the \TE0 mode, which is not negligible at these curvatures.

The coefficients $\chi_0$ and $\rho$ are obtained for each width and curvature by minimizing the loss with $u_\kappa=(\chi_0+\rho q^2)u_w$, summed over the spatial frequencies of 2.2, 2.6, 3.0, 3.5, and 4.0\pum. A weak regularization $\lambda(\chi_0^2+\rho^2\bar q^4)$ with $\lambda=10^{-3}$\um$^4$ and $\bar q=3$\pum\ is added to the loss normalized to its average for widths between 0.40 and 0.55\um. It only matters for widths at which the coupling is small. All the rings in this paper are designed with the same table of coefficients.

For the resonances of the rings, 15 angular orders of the same parity are used, and the complex eigenvalue gives the resonance wavelength and the $Q$. The $Q$ at 1.55\um\ is obtained by a linear interpolation of $\log Q$ between the two neighboring resonances.

The overlap in Fig.~\ref{fig:follow} is defined by
\begin{equation}
F(s)=\frac{\left|\iint E_{\rm loc}^*(y,z)\,E(y,z)\,dy\,dz\right|^2}{\iint|E_{\rm loc}|^2\,dy\,dz\,\iint|E|^2\,dy\,dz} ,
\label{eq:F}
\end{equation}
where $E$ is the electric field of the ring at the position $s$ and $E_{\rm loc}$ is that of the \TE0 mode of the uniform bend. Both are the components normal to the reference path in the cross section normal to this path. The integrals extend to 0.4\um\ beyond both sidewalls and to 0.4\um\ above and below the center of the silicon layer. $F$ is equal to 1 when the two fields differ only by a constant factor. The field $E$ is that of the resonance closest to 1.55\um, and the \TE0 mode is calculated at 1.55\um. With the control, the largest deviation $1-F$ is between 0.10\% and 0.12\% for windows between 0.2 and 0.4\um, and it is the same within 0.01\% when quartic elements are used. When all three components of the electric field are included in the integrals, it is 0.27\%, compared with 3.7\% without the control.

In the FDTD simulations, the grid spacing is 12.5~nm, the ring is excited by a pulsed dipole, and the $Q$ is obtained by harmonic inversion of the field after the source has decayed \cite{mandelshtam1997}. For the CD ring with $W_2=0.90$\um, the $Q$ changes by less than 5\% when the grid spacing is 16.7 or 10~nm. The two methods agree to within 12\% for all the rings in this paper for which both were used. As a check against published data, we simulated the adiabatic ring of Ref.~\cite{su2014} with a radius of 2\um\ and its silicon contact, and obtained a $Q$ of 9530 compared with the simulated value of 9950 reported there. Sidewall roughness and material absorption are not included.


\begin{thebibliography}{99}

\bibitem{gueryodelin2019} D. Gu\'ery-Odelin, A. Ruschhaupt, A. Kiely, E. Torrontegui, S. Mart\'inez-Garaot, and J. G. Muga, Shortcuts to adiabaticity: Concepts, methods, and applications, \href{https://doi.org/10.1103/revmodphys.91.045001}{Rev. Mod. Phys. \textbf{91}, 045001 (2019)}.

\bibitem{demirplak2003} M. Demirplak and S. A. Rice, Adiabatic population transfer with control fields, \href{https://doi.org/10.1021/jp030708a}{J. Phys. Chem. A \textbf{107}, 9937 (2003)}.

\bibitem{berry2009} M. V. Berry, Transitionless quantum driving, \href{https://doi.org/10.1088/1751-8113/42/36/365303}{J. Phys. A: Math. Theor. \textbf{42}, 365303 (2009)}.

\bibitem{sels2017} D. Sels and A. Polkovnikov, Minimizing irreversible losses in quantum systems by local counterdiabatic driving, \href{https://doi.org/10.1073/pnas.1619826114}{Proc. Natl. Acad. Sci. USA \textbf{114}, E3909 (2017)}.

\bibitem{vacanti2014} G. Vacanti, R. Fazio, S. Montangero, G. M. Palma, M. Paternostro, and V. Vedral, Transitionless quantum driving in open quantum systems, \href{https://doi.org/10.1088/1367-2630/16/5/053017}{New J. Phys. \textbf{16}, 053017 (2014)}.

\bibitem{alipour2020} S. Alipour, A. Chenu, A. T. Rezakhani, and A. del Campo, Shortcuts to adiabaticity in driven open quantum systems: Balanced gain and loss and non-Markovian evolution, \href{https://doi.org/10.22331/q-2020-09-28-336}{Quantum \textbf{4}, 336 (2020)}.

\bibitem{yin2022} Z. Yin, C. Li, J. Allcock, Y. Zheng, X. Gu, M. Dai, S. Zhang, and S. An, Shortcuts to adiabaticity for open systems in circuit quantum electrodynamics, \href{https://doi.org/10.1038/s41467-021-27900-6}{Nat. Commun. \textbf{13}, 188 (2022)}.

\bibitem{baksic2017} A. Baksic, R. Belyansky, H. Ribeiro, and A. A. Clerk, Shortcuts to adiabaticity in the presence of a continuum: Applications to itinerant quantum state transfer, \href{https://doi.org/10.1103/physreva.96.021801}{Phys. Rev. A \textbf{96}, 021801(R) (2017)}.

\bibitem{friedrich1985} H. Friedrich and D. Wintgen, Interfering resonances and bound states in the continuum, \href{https://doi.org/10.1103/physreva.32.3231}{Phys. Rev. A \textbf{32}, 3231 (1985)}.

\bibitem{hsu2016} C. W. Hsu, B. Zhen, A. D. Stone, J. D. Joannopoulos, and M. Solja\v{c}i\'c, Bound states in the continuum, \href{https://doi.org/10.1038/natrevmats.2016.48}{Nat. Rev. Mater. \textbf{1}, 16048 (2016)}.

\bibitem{yuan2020} L. Yuan and Y. Y. Lu, Parametric dependence of bound states in the continuum on periodic structures, \href{https://doi.org/10.1103/physreva.102.033513}{Phys. Rev. A \textbf{102}, 033513 (2020)}.

\bibitem{abdrabou2023} A. Abdrabou, L. Yuan, W. Lu, and Y. Y. Lu, Parametric dependence of bound states in the continuum: A general theory, \href{https://doi.org/10.1103/physreva.107.033511}{Phys. Rev. A \textbf{107}, 033511 (2023)}.

\bibitem{bykov2024} D. A. Bykov, E. A. Bezus, A. A. Mingazov, and L. L. Doskolovich, Algebraic approach to finding the number of parameters required to obtain a bound state in the continuum, \href{https://doi.org/10.1103/physreva.109.053525}{Phys. Rev. A \textbf{109}, 053525 (2024)}.

\bibitem{longhi2009} S. Longhi, Quantum-optical analogies using photonic structures, \href{https://doi.org/10.1002/lpor.200810055}{Laser Photonics Rev. \textbf{3}, 243 (2009)}.

\bibitem{garanovich2012} I. L. Garanovich, S. Longhi, A. A. Sukhorukov, and Y. S. Kivshar, Light propagation and localization in modulated photonic lattices and waveguides, \href{https://doi.org/10.1016/j.physrep.2012.03.005}{Phys. Rep. \textbf{518}, 1 (2012)}.

\bibitem{tseng2013} S.-Y. Tseng, Counterdiabatic mode-evolution based coupled-waveguide devices, \href{https://doi.org/10.1364/oe.21.021224}{Opt. Express \textbf{21}, 21224 (2013)}.

\bibitem{tseng2014} S.-Y. Tseng, Robust coupled-waveguide devices using shortcuts to adiabaticity, \href{https://doi.org/10.1364/ol.39.006600}{Opt. Lett. \textbf{39}, 6600 (2014)}.

\bibitem{lee2026a} Y.-K. Lee, Y. Ban, X. Chen, and S.-Y. Tseng, Counter-diabatic driving in a bent mode-evolution coupler, \href{https://doi.org/10.1364/oe.584794}{Opt. Express \textbf{34}, 1214 (2026)}.

\bibitem{lee2026b} Y.-K. Lee and S.-Y. Tseng, Transverse momentum as the counter-diabatic generator in bent waveguide couplers, \href{https://doi.org/10.1364/oe.620137}{Opt. Express \textbf{34}, 48377 (2026)}.

\bibitem{tseng2026bend} S.-Y. Tseng, Counter-diabatic waveguide bends, \href{https://arxiv.org/abs/2612.20460}{arXiv:2612.20460}.

\bibitem{dellavalle2016} G. Della Valle, G. Perozziello, and S. Longhi, Shortcut to adiabaticity in full-wave optics for ultra-compact waveguide junctions, \href{https://doi.org/10.1088/2040-8978/18/9/09lt03}{J. Opt. \textbf{18}, 09LT03 (2016)}.

\bibitem{watts2010} M. R. Watts, Adiabatic microring resonators, \href{https://doi.org/10.1364/ol.35.003231}{Opt. Lett. \textbf{35}, 3231 (2010)}.

\bibitem{song2020} J. H. Song, T. D. Kongnyuy, P. De Heyn, S. Lardenois, R. Jansen, and X. Rottenberg, Low-loss waveguide bends by advanced shape for photonic integrated circuits, \href{https://doi.org/10.1109/jlt.2020.2978420}{J. Lightwave Technol. \textbf{38}, 3273 (2020)}.

\bibitem{liu2021} D. Liu, L. Zhang, Y. Tan, and D. Dai, High-order adiabatic elliptical-microring filter with an ultra-large free-spectral-range, \href{https://doi.org/10.1109/jlt.2021.3091724}{J. Lightwave Technol. \textbf{39}, 5910 (2021)}.

\bibitem{deng2025} Q. Deng \emph{et al.}, Low-loss and low-power silicon ring based WDM 32$\times$100~GHz filter enabled by a novel bend design, \href{https://doi.org/10.1002/lpor.202401357}{Laser Photonics Rev. \textbf{19}, 2401357 (2025)}.

\bibitem{siriani2021} D. F. Siriani and J.-L. Tambasco, Adiabatic guided wave optics---a toolbox of generalized design and optimization methods, \href{https://doi.org/10.1364/oe.415653}{Opt. Express \textbf{29}, 3243 (2021)}.

\bibitem{tambasco2023} J.-L. Tambasco and D. F. Siriani, Expanding the adiabatic design toolbox---more modes, parameters and versatility, \href{https://doi.org/10.1364/oe.507464}{Opt. Express \textbf{31}, 41987 (2023)}.

\bibitem{karpov2026} D. Karpov, Geometrical theory of bend, \href{https://arxiv.org/abs/2612.07520}{arXiv:2612.07520}.

\bibitem{johnson2002b} S. G. Johnson, P. Bienstman, M. A. Skorobogatiy, M. Ibanescu, E. Lidorikis, and J. D. Joannopoulos, Adiabatic theorem and continuous coupled-mode theory for efficient taper transitions in photonic crystals, \href{https://doi.org/10.1103/physreve.66.066608}{Phys. Rev. E \textbf{66}, 066608 (2002)}.

\bibitem{heiblum1975} M. Heiblum and J. H. Harris, Analysis of curved optical waveguides by conformal transformation, \href{https://doi.org/10.1109/jqe.1975.1068563}{IEEE J. Quantum Electron. \textbf{11}, 75 (1975)}.

\bibitem{snyder1983} A. W. Snyder and J. D. Love, \href{https://doi.org/10.1007/978-1-4613-2813-1}{\emph{Optical Waveguide Theory}} (Chapman and Hall, London, 1983).

\bibitem{marcuse1976} D. Marcuse, Curvature loss formula for optical fibers, \href{https://doi.org/10.1364/josa.66.000216}{J. Opt. Soc. Am. \textbf{66}, 216 (1976)}.

\bibitem{delone1991} N. B. Delone and V. P. Krainov, Energy and angular electron spectra for the tunnel ionization of atoms by strong low-frequency radiation, \href{https://doi.org/10.1364/josab.8.001207}{J. Opt. Soc. Am. B \textbf{8}, 1207 (1991)}.

\bibitem{torrontegui2011} E. Torrontegui, S. Ib\'a\~nez, X. Chen, A. Ruschhaupt, D. Gu\'ery-Odelin, and J. G. Muga, Fast atomic transport without vibrational heating, \href{https://doi.org/10.1103/physreva.83.013415}{Phys. Rev. A \textbf{83}, 013415 (2011)}.

\bibitem{an2016} S. An, D. Lv, A. del Campo, and K. Kim, Shortcuts to adiabaticity by counterdiabatic driving for trapped-ion displacement in phase space, \href{https://doi.org/10.1038/ncomms12999}{Nat. Commun. \textbf{7}, 12999 (2016)}.

\bibitem{ladouceur1995} F. Ladouceur and P. Labeye, A new general approach to optical waveguide path design, \href{https://doi.org/10.1109/50.372446}{J. Lightwave Technol. \textbf{13}, 481 (1995)}.

\bibitem{oskooi2010} A. F. Oskooi, D. Roundy, M. Ibanescu, P. Bermel, J. D. Joannopoulos, and S. G. Johnson, Meep: A flexible free-software package for electromagnetic simulations by the FDTD method, \href{https://doi.org/10.1016/j.cpc.2009.11.008}{Comput. Phys. Commun. \textbf{181}, 687 (2010)}.

\bibitem{bharucha1997} C. F. Bharucha, K. W. Madison, P. R. Morrow, S. R. Wilkinson, B. Sundaram, and M. G. Raizen, Observation of atomic tunneling from an accelerating optical potential, \href{https://doi.org/10.1103/physreva.55.r857}{Phys. Rev. A \textbf{55}, R857 (1997)}.

\bibitem{johnson2002} S. G. Johnson, M. Ibanescu, M. A. Skorobogatiy, O. Weisberg, J. D. Joannopoulos, and Y. Fink, Perturbation theory for Maxwell's equations with shifting material boundaries, \href{https://doi.org/10.1103/physreve.65.066611}{Phys. Rev. E \textbf{65}, 066611 (2002)}.

\bibitem{mandelshtam1997} V. A. Mandelshtam and H. S. Taylor, Harmonic inversion of time signals and its applications, \href{https://doi.org/10.1063/1.475324}{J. Chem. Phys. \textbf{107}, 6756 (1997)}; \href{https://doi.org/10.1063/1.477013}{\textbf{109}, 4128(E) (1998)}.

\bibitem{su2014} Z. Su, E. S. Hosseini, E. Timurdogan, J. Sun, G. Leake, D. D. Coolbaugh, and M. R. Watts, Reduced wafer-scale frequency variation in adiabatic microring resonators, in \emph{Optical Fiber Communication Conference} (Optica Publishing Group, 2014), \href{https://doi.org/10.1364/ofc.2014.th2a.55}{paper Th2A.55}.

\end{thebibliography}
\end{document}